\documentclass[aps,pre,twocolumn,showpacs,superscriptaddress]{revtex4-2}  

\usepackage{amsmath}
\usepackage{amssymb}
\usepackage{graphicx}
\usepackage{dcolumn}
\usepackage{bm}
\usepackage{hyperref}
\usepackage{color}
\usepackage{tikz}
\usepackage{tcolorbox}
\usepackage{wrapfig}
\usepackage{xr}
\newcommand{\half}{\tfrac{1}{2}}

\begin{document}


\title{Thermodynamic Geometry of Harmonically Trapped Interacting Particles:
Persistence of Single-Particle Optimal Protocol Structure Towards the Many-Body Limit}

\author{Hana Mir}
\affiliation{Department of Physics, University of California, Berkeley, CA 94720, USA}
\affiliation{Redwood Center for Theoretical Neuroscience, University of California,
Berkeley, CA 94720, USA}

\author{Michael R.\ DeWeese}
\affiliation{Department of Physics, University of California, Berkeley, CA 94720, USA}
\affiliation{Department of Neuroscience, University of California, Berkeley, CA 94720, USA}
\affiliation{Redwood Center for Theoretical Neuroscience, University of California,
Berkeley, CA 94720, USA}


\date{\today}

\begin{abstract}

We study the thermodynamic geometry of many Lennard-Jones interacting overdamped Brownian particles in a two-dimensional harmonic trap, with control parameters trap stiffness $k$ and inverse temperature $\beta$. Using molecular dynamics simulations, we compute the friction tensor, which defines a cost metric over the space of control parameters, for a population of interacting particles in the liquid phase. We find that the friction tensor remains nearly degenerate for all particle numbers, $N$, studied. We show that breaking this degeneracy would require a substantially higher interaction strength or a much lower temperature, which would place the system outside the accessible liquid regime. We also find that the thermodynamically active direction ({\em i.e.}, the direction of travel that results in the greatest dissipation) in $(k,\beta)$ space is determined by the trap geometry rather than the interactions, and is essentially $N$-independent. Our results imply that optimal finite-time protocols for harmonically trapped Lennard-Jones particles in the liquid phase are well approximated by the single-particle result for the $N$ values considered, and could persist in larger systems.
\end{abstract}


\maketitle

\section{Introduction}
\label{sec:intro}

Over the past two decades, the study of nonequilibrium processes has become one of the most active areas of statistical physics. Fluctuation theorems~\cite{Jarzynski1997, CrooksFluctuation1999, Seifert2012, Marconi2008} have established exact relationships between work, free energy, and entropy production arbitrarily far from equilibrium, paving the way to a quantitative theory of finite-time thermodynamic processes and motivating parallel work to design optimal protocols that minimize dissipation for nonequilibrium systems. Not only have these relationships been experimentally verified~\cite{Liphardt2002}, but they have also inspired other experimental applications in single-molecule biophysics ~\cite{BlickleBechinger2012}, colloidal manipulation ~\cite{Martinez2016BrownianCarnot}, and small-scale heat engines ~\cite{Rossnagel2016SingleAtom}. 

The notion that thermodynamic state space carries a geometric structure was supported by early works which established that equilibrium fluctuation theories endow macroscopic state space with a Riemannian metric~\cite{Weinhold1975, Ruppeiner1979} and that minimum dissipation in finite-time processes is related to geodesic motion along a thermodynamic length ~\cite{SalamonBerry1983, SalamonNultonIhrig1984, Schlogl1985, BrodyRivier1995, Crooks2007, FengCrooks2009}. Building on this foundation, the geometric framework of Sivak and Crooks~\cite{SivakCrooks2012} showed that for slowly driven systems, the excess work above the quasistatic limit is governed by the \textit{friction tensor} --- a Riemannian metric on the space of control parameters \cite{BlaberSivak2023, BrandnerSaito2020}. \cite{Wadia2022} provided the friction tensor with a more rigorous mathematical backing by deriving it directly as a perturbative solution to the Fokker-Planck equation. Other recent work has expanded the geometric framework, such as ~\cite{Loos2024} which demonstrated a universal symmetry of optimal control protocols and extended the framework to systems with memory, and ~\cite{ZhongDeWeese2024} extended the framework into the fast driving limit by connecting thermodynamic geometry to optimal transport theory. The main inspiration for this study comes from \cite{Zulkowski2012}, which applied the geometric framework to the canonical example of a single underdamped particle in a harmonic trap, deriving closed-form expressions for the friction tensor and showing that optimal protocols are straight lines in an appropriately rescaled coordinate system. In this study, we aim to expand this to multiple interacting overdamped particles. 

While the single-particle case has been well studied ~\cite{Schmiedl2007, Plata2019, GomezMarin2008, ThenEngel2008, GuptaKlappSivak2023, DAmbrosia2025}, many physical systems of interest, such as colloidal suspensions, trapped ion crystals, or biomolecular assemblies, involve many interacting degrees of freedom simultaneously driven by a shared set of control parameters. A natural and largely open question is how the thermodynamic geometry and structure of optimal protocols change as the number of interacting particles $N$ increases. Some recent work has begun to address optimal control in many-particle settings, such as ~\cite{Wang2025ActiveMatter}, which extended thermodynamic geometry to interacting active matter particles and derived a cost metric for self-propelled particle systems, uncovering a universal trade-off scaling relation absent in passive systems. There has also been work done on geometric optimal control of many-body lattice spin systems \cite{RotskoffCrooks2015, RotskoffCrooksVandenEijnden2017, LouwerseSivak2022}. Other work has considered individually addressable traps for each particle~\cite{arXiv2603}, but the case of $N$ particles interacting through a pairwise potential while sharing a single set of global control parameters remains largely unexplored.

In this paper, we directly address this question by studying $N$ overdamped Brownian particles interacting through a Lennard-Jones potential that are confined in a single shared two-dimensional harmonic trap. We use trap stiffness, $k$, and inverse temperature, $\beta$, as our control parameters, inspired by the set up in ~\cite{Zulkowski2012}. Using molecular dynamic (MD) simulations, we compute the friction tensor directly from equilibrium fluctuations for an increasing number of particles in the liquid phase and investigate how the thermodynamic geometry compares to the exactly solvable single particle limit. Surprisingly, we find that the friction tensor for all particle numbers studied ($N \in \{10,20,50,100\}$) reflects the analytically tractable single particle ($N=1$) case, as it remains nearly degenerate. This implies the two control directions do not generate independent dissipative responses, leaving a null direction in control space along which the excess dissipation vanishes. Similarly, we find that the \textit{thermodynamically active direction}, the direction in $(k, \beta)$ space along which motion is most costly, is also $N$ independent, only depending on the trap geometry. We credit this feature to the dominance of trap energy fluctuations over interaction energy fluctuations, finding that the parameter settings needed to noticeably break the degeneracy would push the system out of the liquid phase and into the crystalline phase. We then explore the crystalline phase, where slow relaxation prevents us from reliably establishing the validity of the slow-driving approximation. 

The remainder of the paper is organized as follows: Section~\ref{sec:theory} introduces the theoretical framework for this work, including the friction tensor and conjugate forces for our system, and an analytical solution for the single particle case. Section~\ref{sec:methods} describes our simulation and analysis methods, and explores the bounds under 
the linear response assumption. Section~\ref{sec:results} presents our main results, and section~\ref{sec:discussion} discusses the physical 
implications of our findings and directions for future work.

\section{Theoretical Framework}
\label{sec:theory}

\subsection{Background}
\label{subsec:friction}

We consider a system coupled to a thermal bath, with microstates $x$ distributed according to the canonical ensemble at equilibrium,
\begin{equation}
    \pi(x|\boldsymbol{\lambda}) = \exp\bigl\{\beta\bigl[F(\boldsymbol{\lambda}) - E(x,\boldsymbol{\lambda})\bigr]\bigr\},
    \label{eq:canonical}
\end{equation}
where $\beta = 1/k_BT$ is the inverse bath temperature, $E(x,\boldsymbol{\lambda})$ is the system energy as a function of microstate $x$ and a set of externally controllable parameters $\boldsymbol{\lambda}$, and $F(\boldsymbol{\lambda}) = -k_BT \ln \sum_x e^{-\beta E(x,\boldsymbol{\lambda})}$ is the free energy.
 
At equilibrium, the probability distribution over microstates is fully determined by the instantaneous values of $\boldsymbol{\lambda}$. However, out of equilibrium, the distribution depends on the entire history of the control parameters, which we denote by the control parameter protocol $\boldsymbol{\Lambda}$~\cite{SivakCrooks2012}. 
 
To accommodate a time-dependent $\beta$, we treat the dimensionless energy $\beta E(x,\boldsymbol{\lambda})$, rather than $E(x,\boldsymbol{\lambda})$ alone, as the fundamental thermodynamic quantity, since it is measured in units of the instantaneous thermal energy scale $k_BT = \beta^{-1}$~\cite{Zulkowski2012, SivakCrooks2012}. The average rate of dimensionless energy flow into the system under a protocol 
$\boldsymbol{\Lambda}$ is then
\begin{equation}
    \left\langle \frac{d}{dt}\bigl[\beta E(x,\boldsymbol{\lambda})\bigr] \right\rangle_{\boldsymbol{\Lambda}},
    \label{eq:energyflow}
\end{equation}
where the angled brackets denotes a nonequilibrium average that depends on the full protocol history, $\boldsymbol{\Lambda}$. This reduces to the familiar expression for the rate of work and heat exchange when $\beta$ is held fixed.
 
The conjugate forces associated with the control parameters are defined as
\begin{equation}
    \boldsymbol{X} \equiv -\frac{\partial(\beta E)}{\partial \boldsymbol{\lambda}}.
    \label{eq:conjforce}
\end{equation}
The excess power delivered to the system relative to a quasistatic process, can be written in terms of the deviation $\Delta \boldsymbol{X}(t_0) \equiv \boldsymbol{X}(t_0) - \langle \boldsymbol{X} \rangle_{\boldsymbol{\lambda}(t_0)}$ of the conjugate force from its instantaneous equilibrium value. Within linear response theory~\cite{Kubo1966}, this deviation is related to the protocol history via
\begin{equation}
    \langle \Delta \boldsymbol{X}(t_0) \rangle_{\boldsymbol{\Lambda}} \approx \int_{-\infty}^{t_0} \boldsymbol{\chi}(t_0 - t')\, \bigl[\boldsymbol{\lambda}(t_0) - \boldsymbol{\lambda}(t')\bigr]\,dt',
\end{equation}
(see Sec.~II.1 of Ref.~\cite{DAmbrosia2025} for a derivation of the first-order response) where the response function $\chi_{ij}(t) \equiv -d\Sigma_{ij}^{\boldsymbol{\lambda}(t_0)}(t)/dt$ characterizes how conjugate force $X_i$ responds at time $t$ to a perturbation in $\boldsymbol{\lambda}_j$ at time zero in terms of the equilibrium correlation function
\begin{equation}
    \Sigma_{ij}^{\boldsymbol{\lambda}(t_0)}(t) \equiv 
    \langle \delta X_j(0)\,\delta X_i(t) \rangle_{\boldsymbol{\lambda}(t_0)}.
\end{equation}
 
For sufficiently slowly varying protocols, the mean excess power takes the quadratic form~\cite{SivakCrooks2012}
\begin{equation}
    \beta(t_0)\,P_\text{ex}(t_0) \approx 
    \left[\frac{d\boldsymbol{\lambda}}{dt}\right]_{t_0}^{T} 
    \cdot\, \boldsymbol{g}(\boldsymbol{\lambda}(t_0)) \,\cdot\, \left[\frac{d\boldsymbol{\lambda}}{dt}\right]_{t_0},
    \label{eq:excess_power}
\end{equation}
where $g_{ij} \equiv \beta(t_0)\,\zeta_{ij}(\boldsymbol{\lambda}(t_0))$ is the \textit{friction tensor},
\begin{equation}
    g_{ij} = \int_0^\infty dt'\, 
    \langle \delta X_j(0)\,\delta X_i(t') \rangle_{\boldsymbol{\lambda}(t_0)}.
    \label{eq:friction_tensor_definition}
\end{equation}
 
The friction tensor endows the control-parameter space with a Riemannian metric~\footnote{Strictly speaking, this is a pseudo-Riemannian metric since it can have null directions along which there is no dissipative cost.}
in a framework referred to as \textit{thermodynamic geometry}~\cite{SivakCrooks2012, Zulkowski2012}. The metric has many important properties, the most relevant for this study being that the optimal paths (paths that minimize dissipation) are given by the geodesics of the metric in the slow driving limit. In general, the friction tensor quantifies the leading excess dissipation generated by finite-rate changes of the control parameters and therefore defines the local cost metric used to construct optimal protocols.

\subsection{System Setup}
\label{subsec:system}

We study $N$ overdamped Brownian particles in two spatial dimensions, subject to a shared harmonic trap and pairwise Lennard-Jones (LJ) interactions governed by the overdamped Langevin equation: 
\begin{equation}
    \gamma\,\dot{\mathbf{x}}_i
    = -\nabla_i U(\mathbf{x}) + \sqrt{\frac{2\gamma}{\beta}}\,\bm{\eta}_i(t),
    \label{eq:eom}
\end{equation}
where $\gamma$ is the drag coefficient, $\beta = 1/k_BT$, $\bm{\eta}_i(t)$ is independent, delta-correlated Gaussian white noise for each particle, satisfying 
$\langle \bm{\eta}_i(t) \cdot \bm{\eta}_j(t') \rangle = 2\,\delta_{ij}\,\delta(t-t')$, with a factor of 2 because of the 2 spatial dimensions. The total potential energy is
\begin{equation}
    U = \frac{k}{2}\sum_i |\mathbf{x}_i|^2
      + 4\varepsilon \sum_{i<j}
        \left[
          \left(\frac{\sigma}{r_{ij}}\right)^{12}
          - \left(\frac{\sigma}{r_{ij}}\right)^{6}
        \right],
    \label{eq:potential}
\end{equation}
with $r_{ij} = |\mathbf{x}_i - \mathbf{x}_j|$. We work in Lennard-Jones reduced units throughout: $\sigma = \varepsilon = \gamma = k_B = 1$.

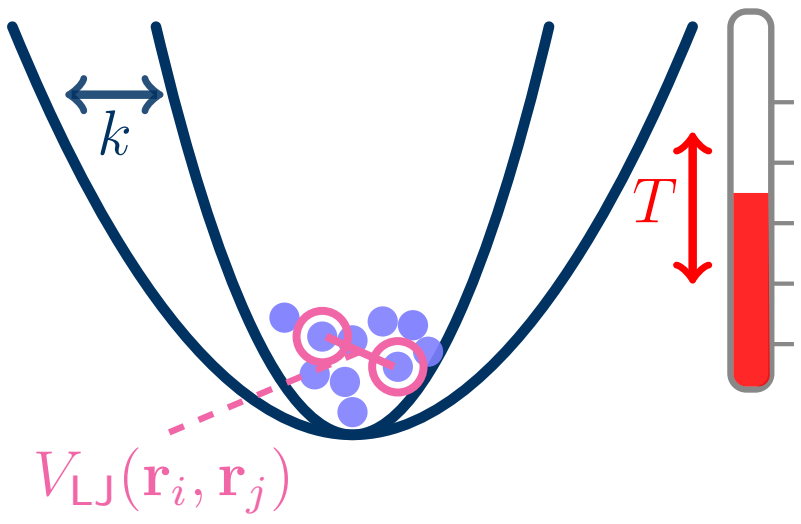
\begin{figure}[htbp]
    \centering
%


\begin{tikzpicture}[
    scale=0.5,
    every node/.style={font=\sffamily},
    particle/.style={circle, fill=blue!50, draw=none},
    highlight/.style={circle, draw=magenta!75, fill=none, line width=1.5pt},
]

\definecolor{BerkeleyBlue}{HTML}{003262}
\definecolor{CalGold}{HTML}{FDB515}
\definecolor{ThermRed}{HTML}{E8593C}
\definecolor{AxisGray}{HTML}{888888}



\draw[BerkeleyBlue, line width=2pt, line cap=round]
    (-2.6, 5.4) parabola bend (0, 0) (2.6, 5.4);
\draw[BerkeleyBlue, line width=2pt, line cap=round]
    (-4.5, 5.4) parabola bend (0, 0) (4.5, 5.4);
\filldraw[particle, opacity=0.90] ( 0.00,  0.30) circle (0.20);  
\filldraw[particle, opacity=0.90] (-0.50,  0.80) circle (0.20);  
\filldraw[particle, opacity=0.90] ( 0.60,  0.90) circle (0.20);  
\filldraw[particle, opacity=0.90] (-.10,  .70) circle (0.20);  
\filldraw[particle, opacity=0.90] ( 1.0,  1.10) circle (0.20);  
\filldraw[particle, opacity=0.90] (-0.40,  1.30) circle (0.20);  
\filldraw[particle, opacity=0.90] ( 0.40,  1.50) circle (0.20);  
\filldraw[particle, opacity=0.90] ( 0.00,  1.25) circle (0.20);  
\filldraw[particle, opacity=0.95] (-0.90,  1.55) circle (0.20);  
\filldraw[particle, opacity=0.95] ( 0.80,  1.45) circle (0.20);  

\draw[highlight] (0.60,  0.90) circle (0.34);
\draw[highlight] ( -0.40,  1.30) circle (0.34);
\draw[magenta!75, line width=1.5pt] (-0.35, 1.30) -- (0.55, 0.90);

\draw[magenta!75, dashed, line width=1.2pt]
   ( 0.1,  1.1) -- ( -2.5,  -0.00);

\node[magenta!75, font=\sffamily\large] at (-2.50, -0.6)
    {$V_\text{LJ}(\mathbf{r}_i, \mathbf{r}_j)$};

\draw[<->, BerkeleyBlue, line width=1.6pt, opacity=0.85]
    (-3.80, 4.50) -- (-2.5, 4.50);


\node[BerkeleyBlue, font=\sffamily\large\itshape] at (-3.150, 4.0) {$k$};

\draw[AxisGray, line width=1.2pt]
    (5.00, 0.811)
    arc[start angle=180, end angle=270, radius=0.211]
    -- (5.329, 0.60)
    arc[start angle=270, end angle=360, radius=0.211]
    -- (5.54, 5.389)
    arc[start angle=0, end angle=90, radius=0.211]
    -- (5.211, 5.60)
    arc[start angle=90, end angle=180, radius=0.211]
    -- cycle;

\fill[red, opacity=0.85]
    (5.04, 0.81)
    arc[start angle=180, end angle=270, radius=0.17]
    -- (5.37, 0.64)
    arc[start angle=270, end angle=360, radius=0.15]
    -- (5.50, 3.20)
    -- (5.04, 3.20)
    -- cycle;

\foreach \y in {1.2, 2.0, 2.8, 3.6, 4.4} {
    \draw[AxisGray, line width=0.8pt]
        (5.54, \y) -- (5.84, \y);
}

\draw[<->, red, line width=1.6pt]
    (4.5, 2.0) -- (4.5, 4.00);

\node[red, font=\sffamily\large\itshape] at (4.0, 3.10) {$T$};



\end{tikzpicture}

    \caption{
        Schematic of system set up: $N$ overdamped Brownian particles in a harmonic trap interacting through a pairwise Lennard-Jones potential (pink), $V_{LJ}$. Our control parameters are the stiffness of the trap, $k$, and inverse temperature, $\beta$.
    }
    \label{fig:taurelax}
\end{figure}

Our control parameters are the trap stiffness $k$ and inverse temperature
$\beta$, so that $\boldsymbol{\lambda} = (k, \beta)$ and the associated conjugate forces~\eqref{eq:conjforce} are
\begin{align}
    X_k &= -\frac{\partial(\beta H)}{\partial k}
          = -\tfrac{1}{2}\beta\sum_i|\mathbf{x}_i|^2 \equiv -\beta Q,
    \label{eq:Xk} \\
    X_\beta &= -\frac{\partial(\beta H)}{\partial\beta}
             = -\tfrac{1}{2}k\sum_i|\mathbf{x}_i|^2 - V_\text{LJ}
             \equiv -(kQ + V),
    \label{eq:Xbeta}
\end{align}
where we define $Q \equiv \half\sum_i|\mathbf{x}_i|^2$ and
$V \equiv V_\text{LJ}$ for compactness.

\subsection{Friction Tensor}
\label{subsec:correlations}

Substituting Eqs.~\eqref{eq:Xk}--\eqref{eq:Xbeta} into the friction tensor
definition~\eqref{eq:friction_tensor_definition} and expanding the fluctuation products, we
obtain
\begin{align}
    \langle\delta X_k(0)\delta X_k(t)\rangle
      &= \beta^2 \langle\delta Q(0)\delta Q(t)\rangle, \\
    \langle\delta X_\beta(0)\delta X_\beta(t)\rangle
      &= k^2\langle\delta Q(0)\delta Q(t)\rangle  \\
      &+ 2k\langle\delta Q(0)\delta V(t)\rangle
        + \langle\delta V(0)\delta V(t)\rangle, \notag\\
    \langle\delta X_k(0)\delta X_\beta(t)\rangle 
      &= \langle\delta X_\beta(0)\delta X_k(t)\rangle  \\ 
      &= k\beta\langle\delta Q(0)\delta Q(t)\rangle
        + \beta\langle\delta V(0)\delta Q(t)\rangle \notag.
\end{align}
Defining time-integrated correlation functions
\begin{equation}
    I_{AB} \equiv \int_0^\infty C_{AB}(t)\,dt,
    \quad
    C_{AB}(t) \equiv \langle\delta A(0)\delta B(t)\rangle,
\end{equation}
the friction tensor takes the explicit form
\begin{equation}
    \zeta_{ij} =
    \begin{pmatrix}
      \beta^2 I_{QQ} & \beta(k\,I_{QQ} + I_{QV}) \\
      \beta(k\,I_{QQ} + I_{QV}) & k^2 I_{QQ} + 2k\,I_{QV} + I_{VV}
    \end{pmatrix}.
    \label{eq:zeta_explicit}
\end{equation}
The three correlation integrals $I_{QQ}$, $I_{QV}$, and $I_{VV}$ are evaluated numerically from equilibrium MD trajectories, as described in Sec.~\ref{sec:methods}.

\subsection{Single-Particle Analytical Result and Metric Degeneracy}
\label{subsec:degeneracy}

For a single overdamped particle ($N=1$) in a 2D harmonic trap with no interactions ($V=0$), the correlation functions can be evaluated analytically. \cite{Zulkowski2012} does this for a single underdamped particle, as well. 
Using equipartiton, Isserlis's theorem and the Ornstein-Uhlenbeck solution for $\mathbf{x}(t)$, one finds:
\begin{equation}
    C_{QQ}(t) = \frac{1}{(\beta k)^2}\,e^{-2k|t|/\gamma},
\end{equation}
giving
\begin{equation}
    I_{QQ} = \frac{\gamma}{2\beta^2 k^3}.
    \label{eq:IQQ_analytic}
\end{equation}
Since $V = 0$, $I_{QV} = I_{VV} = 0$, the friction tensor reduces to
\begin{equation}
    \zeta_{ij}^{(N=1)} = \frac{\gamma}{2}
    \begin{pmatrix}
      1/k^3 & T/k^2 \\
      T/k^2 & T^2/k
    \end{pmatrix},
    \label{eq:zeta_analytic}
\end{equation}
where the factor of 2 arises from the two translational degrees of freedom.

A crucial property of the metric in Eq.~\eqref{eq:zeta_analytic} is that it is rank 1, and therefore its determinant vanishes:
\begin{equation}
    \det\bigl(\zeta_{ij}^{(N=1)}\bigr)
    = \frac{\gamma^2}{4}
      \left(\frac{T^2}{k^4} - \frac{T^2}{k^4}\right) = 0.
    \label{eq:det_zero}
\end{equation}
This degeneracy arises because $V=0$ makes the conjugate forces $X_k = -\beta Q$ and $X_\beta = -kQ$ linearly dependent via $X_\beta = (k/\beta)X_k$. Therefore, the two-dimensional parameter space has only one degree of freedom.

Traveling along the null direction of the metric costs zero dissipation, and can be found by setting $ds^2 = \zeta_{ij}d\boldsymbol{\lambda}^i d\boldsymbol{\lambda}^j = 0$. Using Eq.~\eqref{eq:zeta_analytic} with $\gamma = 1$:
\begin{equation}
    ds^2 = \frac{1}{2k^3}(dk + Tk\,dT)^2 = 0
    \implies
    \frac{dk}{dT} = -Tk,
\end{equation}
which integrates to the null geodesic condition: 
\begin{equation}
    k\,e^{-T^2/2} = C
    \label{eq:null_geodesic}
\end{equation}
for constant $C$. Protocols that vary $k$ and $T$ simultaneously along this curve are therefore dissipation-free in the single-particle limit.

For $N > 1$ particles with LJ interactions, $V \neq 0$, and the conjugate forces $X_k = -\beta Q$ and $X_\beta = -(kQ + V)$ are no longer perfectly linearly dependent. The metric is therefore expected to become non-degenerate, with $\det(\zeta) > 0$. Whether the degeneracy is lifted in a physically significant way in the liquid phase is the central question of this paper.

\section{Methods}
\label{sec:methods}

\subsection{Simulation Details}
\label{subsec:simulation}

We performed overdamped Brownian dynamics simulations using LAMMPS~\cite{Thompson2022} with the \texttt{fix brownian} integrator, which implements Eq.~\eqref{eq:eom} directly. Particles were confined to a quasi-2D geometry 
with a simulation box of dimensions $500\sigma \times 500\sigma$, sufficiently large to make boundary effects negligible. The LJ potential was truncated and shifted at $r_c = 2.5\sigma$ 
to avoid energy discontinuities. All simulations were performed in LJ reduced units ($\sigma = \varepsilon = \gamma = k_B = 1$) with a timestep $\Delta t = 10^{-4}\,\tau_{LJ}$ where $\tau_{LJ}=\sigma^2 \gamma/\varepsilon$ is the natural LJ time unit, and $\tau_{LJ}=1$ in reduced LJ units. 

We studied $N = 10, 20, 50$, and $100$ particles, sweeping over an $8\times8$ grid of trap stiffnesses $k \in \{0.3, 0.4, \ldots, 1.0\}$ and temperatures $T \in \{1.5, 1.7, \ldots, 2.9\}$ for a total of $64$ grid points per $N$. This parameter range was chosen to ensure liquid-phase behavior for all $N$'s studied, as verified by the radial distribution function $g(r)$ (see Sec.~\ref{subsec:bounds}). Each $(N, k, T)$ combination was simulated for $50$ independent replicas, each with a different random seed and $6 \times 10^5$ timesteps ($t_\text{total} = 60\,\tau_{LJ}$) following a $2 \times 10^4$ timestep equilibration period. At each timestep, we recorded $Q$ and $V$.

\subsection{Friction Tensor Computation}
\label{subsec:friction_comp}

The correlation functions $C_{QQ}(t)$, $C_{QV}(t) = C_{VQ}(t)$, and $C_{VV}(t)$ were computed for each replica using FFT-based autocorrelation, which is mathematically equivalent to the direct summation method but orders of magnitude faster for long time series\cite{AllenTildesley2017}. For a time series $f$ of length $M$, the FFT of $f$ is multiplied by its complex conjugate in frequency space, and the inverse FFT gives the autocorrelation at all lags simultaneously. The result is normalized at each lag, $\tau$, by the number of contributing pairs, $M - \tau/\Delta t$ , to correct for the decreasing sample size at large lags. Correlation functions were computed up to a maximum lag $t_\text{max} = 10\,\tau_{LJ}$, sufficient for $C_{QQ}$ to decay to zero for all $(N, k, T)$ points studied (see \ref{app:lagcheck}). 

Equilibrium means were estimated jointly from the 50 independent replicas at each state point (see Sec.~\ref{app:meanestimation}). Correlation functions were computed using equilibrium means averaged over 50 independent runs, averaged over replicas, and corrected for the finite number of replicas (see \ref{app:correlationchecks}).
The friction tensor elements were then computed from Eq.~\eqref{eq:zeta_explicit}.

We validated the friction tensor computation for $N=1$ against the analytical result~\eqref{eq:zeta_analytic}, finding agreement to within $\sim 3\%$, which is consistent with the statistical inefficiency, $s$, from finite MD trajectories\cite{AllenTildesley2017, FriedbergCameron1970}.

\subsection{Simulation bounds }
\label{subsec:bounds}

Our analysis focuses on the physically interesting liquid regime of the harmonically trapped 
LJ system where particles interact significantly through the LJ potential compared to a dilute gas, but the system remains in a well-defined equilibrium state without the frozen structure of a crystal \cite{HansenMcDonald2006}. 
Many studies have explored the critical points of Lennard-Jones systems, but because of our harmonically constrained model, we do not expect these measured values to hold in our system~\cite{Mastny2007, Thorneywork2014, PerezPellitero2006, Khrapak2011}. Instead, to ensure that all simulated parameter combinations correspond to the liquid phase, we compute the radial distribution function $g(r)$ for each $(N, k, T)$ combination using the LAMMPS \texttt{compute rdf} command. Liquid-phase behavior was identified by the presence of a single dominant first peak near $r \approx 1.12\sigma$, the LJ potential minimum, with damped oscillations decaying to $g(r) = 1$ by $r \approx 3$--$4\sigma$. Parameter combinations showing sharp, persistent peaks characteristic of crystalline order were excluded from analysis. The lower temperature bound $T \geq 1.5$ was chosen conservatively above the liquid-solid transition, which we found shifts to higher $T$ as $N$ increases due to increased local density in the trap center.

The Sivak-Crooks framework for optimal protocols assumes linear response, with the slow driving approximation requiring $\tau_\text{protocol} \gg \tau_\text{relax}$, where $\tau_\text{protocol}$ is the characteristic timescale over which the control parameters change appreciably, defined locally by
\begin{equation}
\tau_\text{protocol}^{-1}(t)=\max\left(\left|\frac{\dot{k}}{k}\right|,\left|\frac{\dot{\beta}}{\beta}\right|\right),
\end{equation}
and $\tau_\text{relax}$ is the system's equilibrium relaxation time. We extracted $\tau_\text{relax}$ at each $(N, k, T)$ point by fitting the normalized $C_{QQ}(t)$ to an exponential decay $e^{-t/\tau_\text{relax}}$. Across the interacting liquid-state grid, the fitted relaxation times ranged from $0.133\tau_{\rm LJ}$ to $1.616\tau_{\rm LJ}$, differing from the integrated relaxation times by a median of 7.6\% which supports a single effective relaxation timescale for $Q$ in the liquid phase (see ~\ref{app:relaxation}). We find that $\tau_\text{relax}$ decreases with increasing $N$ (Fig. \ref{fig:taurelax}), consistent with the harmonic trap providing a stronger effective restoring force per particle as $N$ grows. 

\begin{figure}[htbp]
    \centering
    \includegraphics[width=\columnwidth]{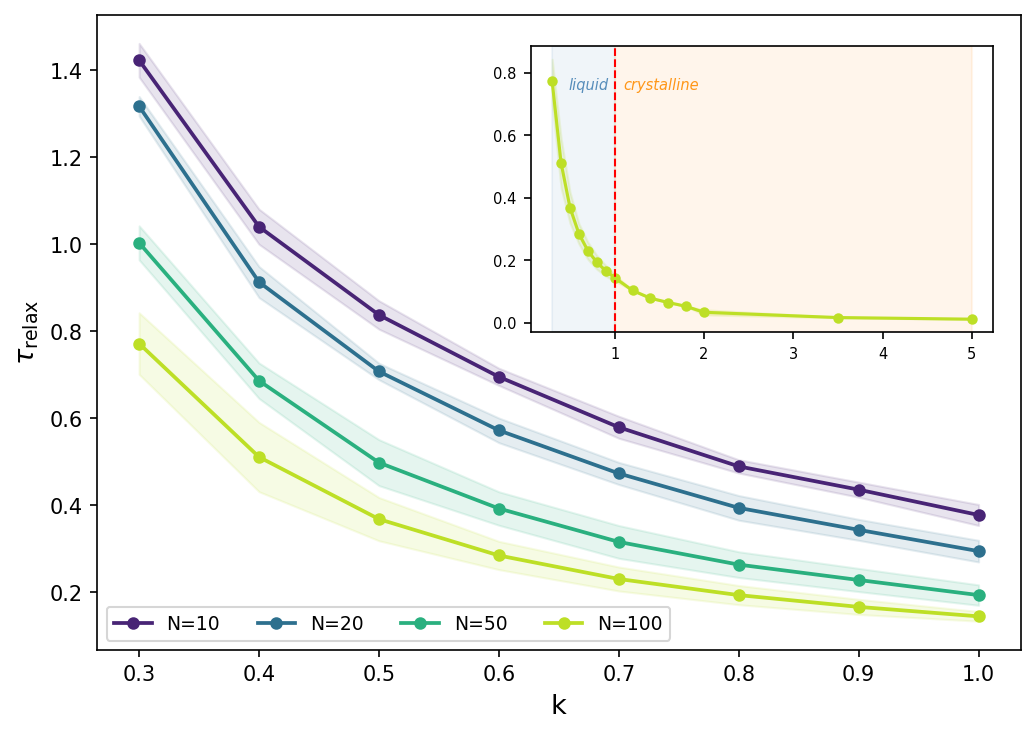}
    \caption{
        Relaxation time $\tau_\text{relax}$ as a function of trap stiffness $k$, 
        averaged over temperature $T$, for different $N$ values indicated by color. The shaded region represents $\pm 1$ standard deviation. $\tau_\text{relax}$ decreases with increasing $N$, suggesting that the separation of timescales required for slow driving becomes easier to achieve as $N$ grows. The inset shows $\tau_\text{fast}$ vs.\ $k$ for $N=100$ over an extended $k$ range including the crystalline regime. The relaxation time continues to 
        decrease with $k$ across the liquid-crystal boundary, consistent with  $\tau_\text{relax} \sim \gamma/k$. We did not map the precise location of this boundary- the inset simply labels each point as liquid or crystalline based on the criteria of Sec.~\ref{subsec:bounds}.
    }
    \label{fig:taurelax}
\end{figure}

\begin{figure}[htbp]
    \centering
    \includegraphics[width=\columnwidth]{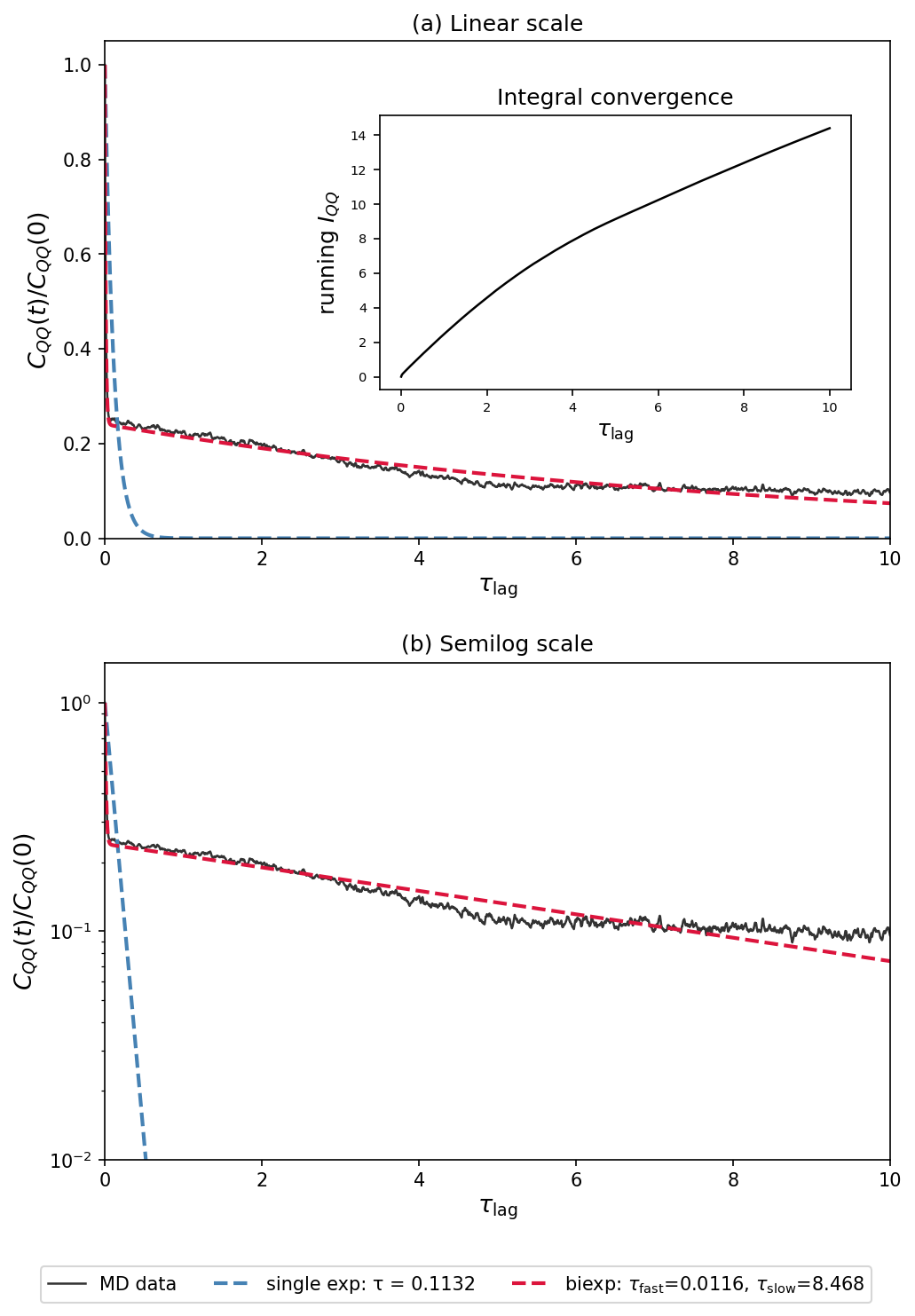}
    \caption{
        Normalized $C_{QQ}$ vs. time lag for a representative point in the crystalline phase ($k=5.0, T=0.5, N=100$) averaged over 10 runs. The black line shows MD data, the red dashed line shows the bi-exponential fit and the blue dashed line shows the singular exponential fit. The bi-exponential fit captures the data far better than the single exponential, correctly tracking the slowly decaying, non-zero tail. The inset shows the running integral of $C_{QQ}$, which continues to increase appreciably throughout the integration window of $10\tau_{\rm LJ}$. 
    }
    \label{fig:crystal}
\end{figure}

Finally, we extended the simulations to the crystalline regime with $k \in \{2.0, 3.5, 5.0\}$, $T \in \{0.5, 0.8, 1.2\}$, $N \in \{50,100\}$ where we find sharp, persistent peaks in $g(r)$. To characterize this regime more carefully, we fit $C_{QQ}(t)$ to a sum of two exponentials,
\begin{equation}
    C_{QQ}(t)/C_{QQ}(0) = A\,e^{-t/\tau_\text{fast}} 
    + (1-A)\,e^{-t/\tau_\text{slow}},
\end{equation}
rather than a single exponential. We find that this bi-exponential form better describes the data, as a single exponential fit decays to zero prematurely, failing to capture the slowly decaying tail present in the correlation function, as shown in Fig.~\ref{fig:crystal}.

This fit reveals two well-separated timescales: A dominant, fast component that carries most of the decay amplitude ($A \approx 0.60$--$0.95$ across the points studied) and follows the same $\tau_\text{fast} \sim \gamma/k$ scaling found throughout the liquid phase (Fig.~\ref{fig:taurelax}), and the subdominant, slow component $\tau_\text{slow}$, which is small in amplitude but not negligible. This slow timescale describes a real, persistent correlation intrinsic to the crystalline structure, showing how collective rearrangements relax much slower than individual-particle motion within the trap. While the liquid-state correlation functions exhibit residual fluctuations about zero at long lags, many crystalline correlation functions retain a substantial positive tail throughout the observation window (see \ref{app:correlationchecks}). Consequently, the Green-Kubo integral, $I_{QQ}=\int_0^\infty C_{QQ}(t)\,dt$, continues to increase appreciably over the available integration window (Fig. \(\ref{fig:crystal}\) inset), and the fast relaxation time alone is insufficient to establish the validity of the slow-driving approximation in this regime (see Sec.~\ref{app:relaxation}).

We emphasize that the precise location of the liquid-crystal boundary is not sharply defined in our data, as it depends on $N$, $k$, and $T$ jointly, and at finite $N$ there is no reason to expect a single sharp transition. Rather than attempting to map this boundary precisely, we restrict our main analysis to the parameter range $k \in [0.3, 1.0]$, $T \in [1.5, 2.9]$, verified to be safely within the liquid phase by both the $g(r)$ criterion (~\ref{subsec:bounds}) and the convergence of $I_{QQ}$ subject to finite sampling effects (see \ref{app:correlationchecks}). The crystalline points discussed here lie well outside this range and are used only to illustrate the emergence of additional relaxation timescales and the resulting limitations of our numerical approach, not to characterize the crystal phase itself.

\section{Results}
\label{sec:results}

\subsection{Near-Degeneracy of the Friction Tensor}
\label{subsec:degeneracy_results}

\begin{figure}[htbp]
    \centering
    \includegraphics[width=\columnwidth]{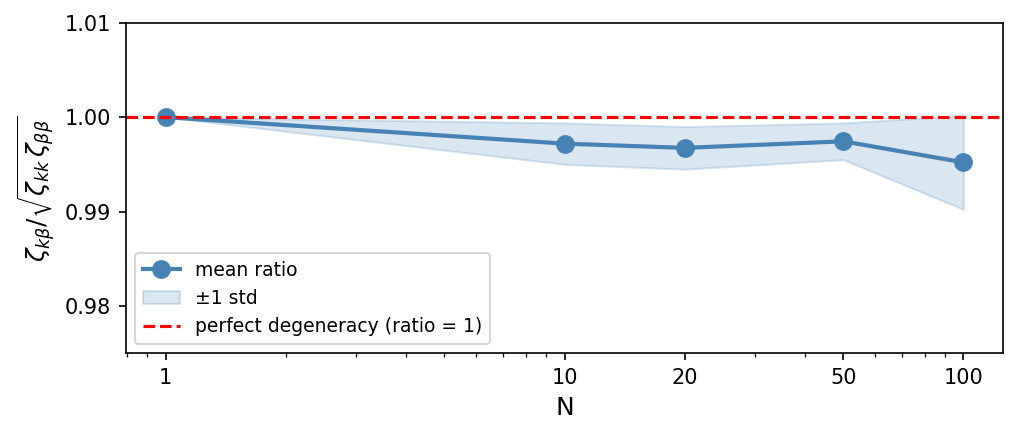}
    \caption{
        Ratio $\zeta_{k\beta}/\sqrt{\zeta_{kk}\,\zeta_{\beta\beta}}$ as a function of $N$, averaged over all liquid-phase $(k,T)$ grid points. The ratio is exactly 1 for the $N=1$ case, and remains $\approx 0.99$ for all other $N$'s studied, indicating that the friction tensor is nearly degenerate throughout. Error bars show $\pm 1$ standard deviation over the grid. The dashed red line at 1.0 indicates perfect degeneracy.
    }
    \label{fig:ratio}
\end{figure}

Figure~\ref{fig:ratio} shows the ratio $\zeta_{k\beta}/\sqrt{\zeta_{kk}\,\zeta_{\beta\beta}}$ for each $N$, averaged over all liquid-phase $(k,T)$ grid points. For a positive-semidefinite matrix, this ratio is bounded above by 1, with equality if and only if $\det(\zeta) = 0$, i.e.\ the matrix is exactly rank-1. Values close to 1 therefore indicate near-degeneracy of the friction tensor.

We find that the ratio is $0.997 \pm 0.003$ for all $N$, with no statistically significant trend as $N$ increases from 10 to 100. The friction tensor is nearly rank-1 throughout the liquid phase, and the many-body interactions do not appreciably lift the single-particle degeneracy established analytically in Sec.~\ref{subsec:degeneracy}.

To verify that the weak dependence on particle number is not an artifact of averaging over the parameter grid, we compared the ratio at fixed $(k,T)$ across particle numbers. Across the 64 liquid-state points, the median absolute change between $N=10$ and $N=100$ is $8.40\times10^{-4}$, with $96.9\%$ of state points changing by less than $10^{-2}$.

\subsection{Physical Origin of the Degeneracy}
\label{subsec:origin}

\begin{figure}[htbp]
    \centering
    \includegraphics[width=\columnwidth]{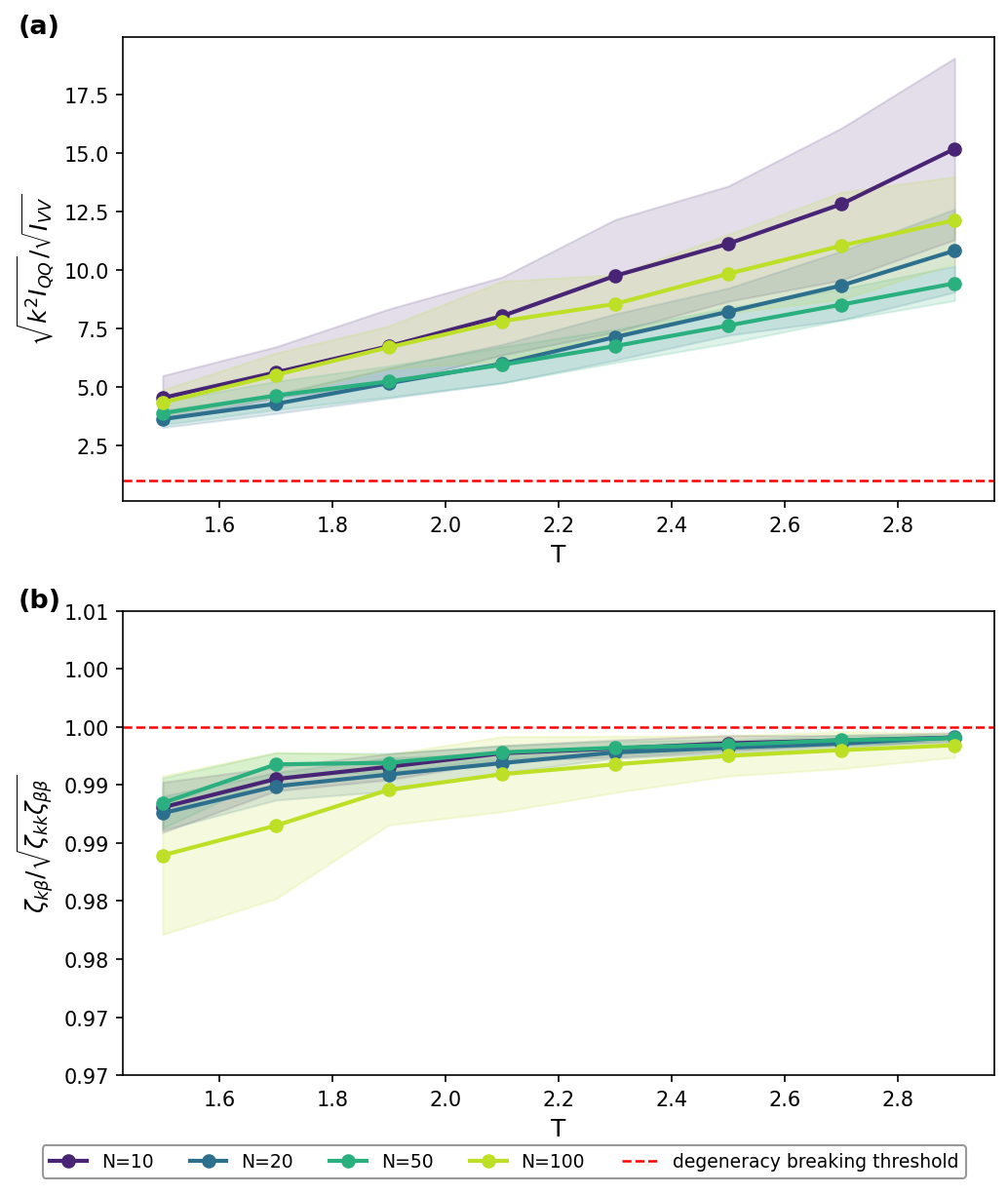}
    \caption{
        (a)Ratio of ${\sqrt{k^2 I_{QQ}}}/{\sqrt{I_{VV}}}$ vs temperature $T$ averaged over the stiffness grid for different numbers of particles, $N=10,20,50,100$.
        The ratio increases monotonically as $T$ increases for all $N$'s studied, indicating that degeneracy could be broken by a sufficient decrease in temperature. (b) Ratio of $\zeta_{k\beta}/\sqrt{\zeta_{kk}\,\zeta_{\beta\beta}}$ vs temperature $T$ averaged over the stiffness grid for $N=10,20,50,100$.
        The ratio decreases as $T$ is lowered for all population sizes we considered, 
        showing that the ``near-degeneracy" feature is not only due to numerical noise --- the system also becomes less degenerate at lower temperatures. Error bars show $\pm 1$ standard deviation over the grid. The dashed red line at 1.0 indicates perfect degeneracy.
    }
    \label{fig:fluctuation}
\end{figure}

The near-degeneracy persists because trap energy fluctuations dominate over LJ interaction energy fluctuations throughout the liquid phase. The relevant comparison is between $\sqrt{k^2 I_{QQ}}$, which characterizes trap energy fluctuations, and $\sqrt{I_{VV}}$, which characterizes interaction energy fluctuations. Figure \ref{fig:fluctuation}(a) shows the ratio ${\sqrt{k^2 I_{QQ}}}/{\sqrt{I_{VV}}}$ as a function of $T$ averaged over varying $k$'s. The ratio increases monotonically with T, as increasing the temperature will cause particles to spread farther apart, amplifying the trap energy fluctuations ($I_{QQ}$) while simultaneously decreasing the LJ interaction fluctuations ($I_{VV}$). In contrast, varying $k$ at fixed $T$ produces no clear trend. From Fig \ref{fig:fluctuation}(a), we can estimate the interaction strength at which trap and interaction energy fluctuations become comparable, $\epsilon^* = \epsilon c^*$ where $c^* = k \sqrt{I_{QQ}/I_{VV}}$. Assuming that the interaction-energy fluctuation amplitude scales linearly with \(\epsilon\), while the trap contribution remains approximately unchanged, this suggests an interaction strength of order $4\epsilon \lesssim \epsilon^* \lesssim 15\epsilon$ (depending on other parameter values) in order for the degeneracy to break. Confirming this estimate would require additional simulations at varying interaction strengths.

Studying figure \ref{fig:fluctuation}(b) reveals that the deviation from perfect degeneracy is not purely numerical noise. The ratio $\zeta_{k\beta}/\sqrt{\zeta_{kk}\,\zeta_{\beta\beta}}$ decreases systematically at lower temperatures, indicating that lower temperatures genuinely lift the degeneracy. Therefore, we find that decreasing temperature or increasing the interaction strength seem to be the most direct routes towards breaking the degeneracy. However, this regime coincides with crystallization (Sec.~\ref{subsec:bounds}), meaning the system exits the liquid phase before the degeneracy can fully lift. Hence, we find the friction tensor to be near-degenerate throughout the  liquid phase for all $N$'s studied.

\subsection{Active Eigenvector of the Friction Tensor}
\label{subsec:active}

Despite the nearly rank=1 friction tensor, we can define a direction in $(k, \beta)$ space along which finite-time driving incurs maximum dissipation. We call this the \textit{thermodynamically active direction}, defined as the eigenvector $\mathbf{v}_\text{active}$ of $\zeta$ corresponding to its largest eigenvalue $\ell_\text{large}$. The complementary (near-null) eigenvector corresponds to $\ell_\text{small} \approx 0$, along which motion costs negligible dissipation. This is related to the null geodesic condition~\eqref{eq:null_geodesic}.

\begin{figure}[htbp]
    \centering
    \includegraphics[width=\columnwidth]{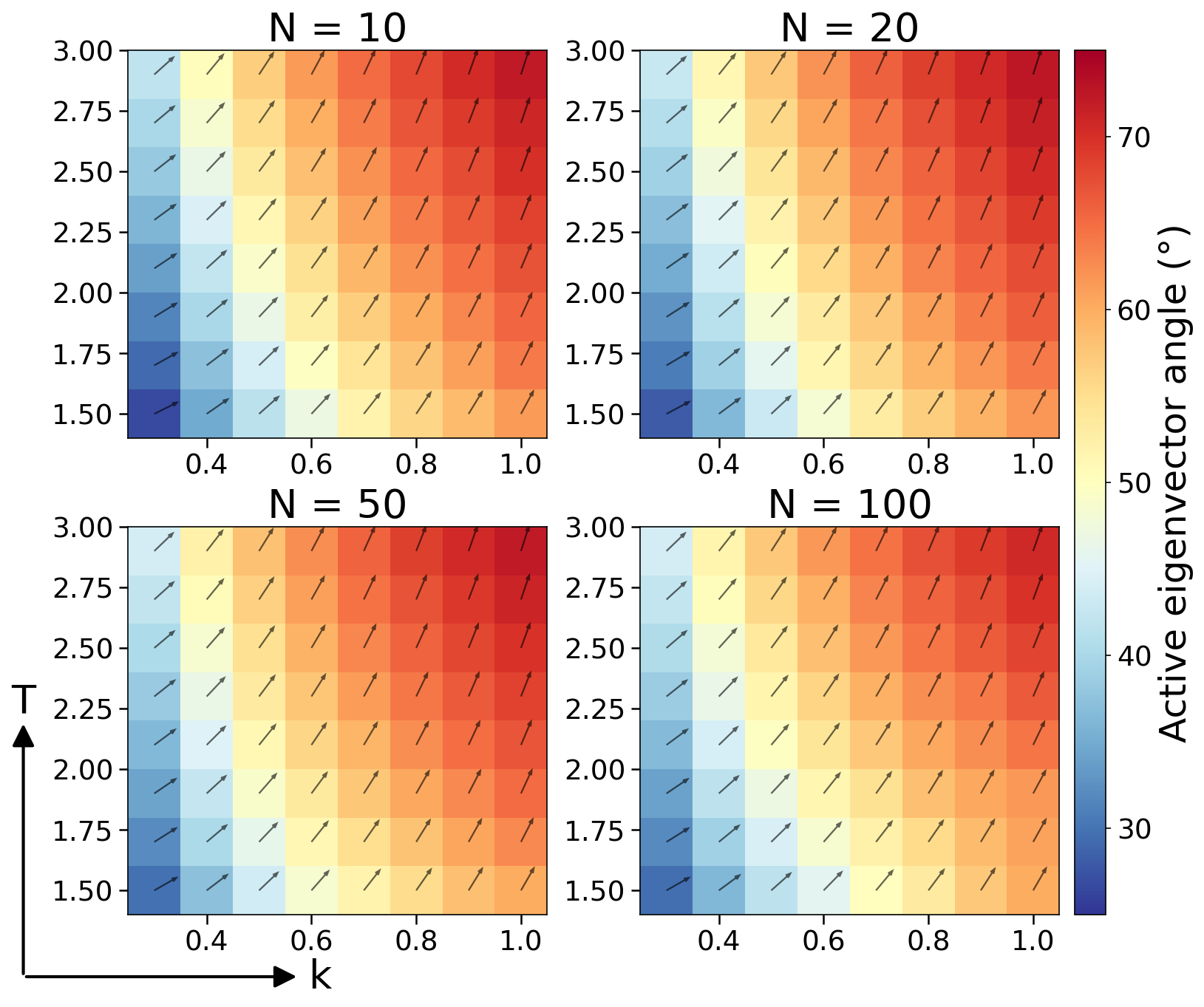}
    \caption{
        Active eigenvector direction of the friction tensor in $(k,T)$ parameter space for $N = 10, 20, 50, 100$. The active direction is nearly identical across all $N$, and rotates systematically from $\approx 27^\circ$ at low $k$ to $\approx 71^\circ$ at high $k$. Color shows the angle in degrees between $\mathbf{v}_\text{active}$ and the $k$-axis, and the arrows show the actual direction of $\mathbf{v}_\text{active}$.
    }
    \label{fig:heatmap}
\end{figure}

Figure~\ref{fig:heatmap} shows the angle of $\mathbf{v}_\text{active}$
measured from the $k$-axis, as a heatmap over the $(k,T)$ parameter space
for each $N$. Although the natural control parameter space is $(k, \beta)$, we display results as a function of $T = 1/\beta$ for consistency with other figures. Quiver arrows show the actual eigenvector directions.

From figure \ref{fig:heatmap}, we can see the active direction varies systematically with both $k$ and $T$. It rotates from $\approx 27^\circ$ at $(k=0.3, T=1.5)$ to $\approx 71^\circ$ at $(k=1.0, T=2.9)$, for a total rotation of $\sim 44^\circ$. At low $k$ (soft trap), the active direction is closer to the $k$-axis, meaning changes in $k$ are relatively more dissipative than changes in $\beta$ where $\beta = 1/T$. At high $k$ (stiff trap), the active direction rotates beyond $45^\circ$, indicating that changes in $\beta$ become comparably costly. 

We can explain the increasing cost of changing $T$ as compared to $k$ by considering the sensitivity of the equilibrium particle distribution to
each control parameter. In the noninteracting limit, the
characteristic width of the particle distribution scales as
$\ell\sim(\beta k)^{-1/2}$, such that
\begin{equation}
    \frac{d\ell}{\ell}
    =-\frac{1}{2}\left(
    \frac{dk}{k}+\frac{d\beta}{\beta}
    \right).
\end{equation}
As $k$ increases and $\beta$ decreases ($T$ increases), the contribution from $dk$ becomes smaller while that from $d\beta$ becomes larger. Since dissipation arises from the lag of the particle distribution behind its instantaneous equilibrium state, this shift in sensitivity explains the rotation of the active direction toward the $\beta$-axis. The dominance of trap-energy fluctuations discussed in \ref{subsec:origin} 
suggests that this interpretation could approximately extend to the interacting liquid.

\begin{figure}[htbp]
    \centering
    \includegraphics[width=\columnwidth]{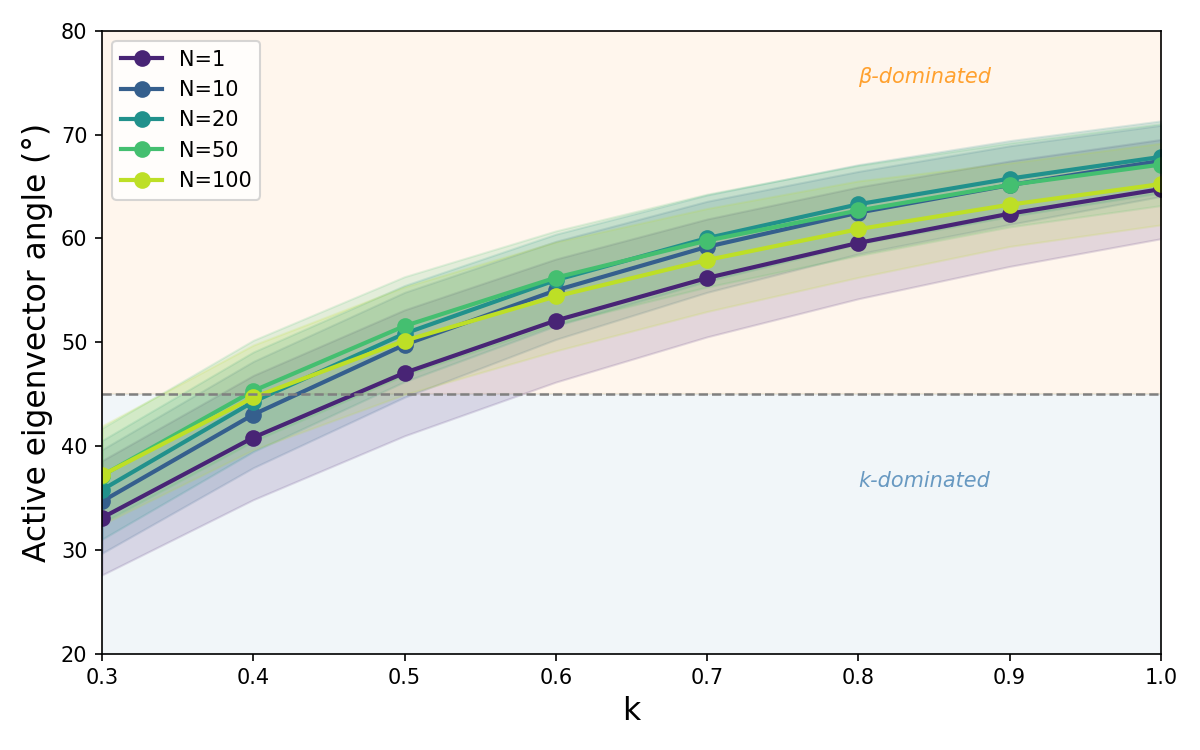}
    \caption{
        Active eigenvector angle vs. trap stiffness $k$ for $N = 1, 10, 20, 50, 100$, averaged over the temperature grid. The curves lie on top of each other within statistical uncertainty, demonstrating that the thermodynamically active direction is approximately $N$-independent. Shading shows $\pm 1$ standard deviation over $T$. The dashed line at $45^\circ$ separates the $k$ dominated regime (blue, below), where changes in $k$  incur greater dissipation, from the $\beta$ dominated regime (orange, above), where changes in $\beta=1/T$ are more costly.
    }
    \label{fig:angle_vs_k}
\end{figure}

We also find, for the $N$ values considered, that the active eigenvector field is essentially $N$ independent. Figure~\ref{fig:angle_vs_k} shows the active direction angle as a function of $k$, averaged over $T$, for all $N$ values studied.

Observing figure \ref{fig:angle_vs_k}, we find the five curves (one for each $N$ value, including $N=1$) lie on top of each other within statistical uncertainty. At fixed $k$, the temperature averaged active-direction angle varies by at most $2.62^\circ$ among the interacting systems, which is consistent with statistical noise from the finite number of simulation replicas. This indicates that the active direction is determined by the trap geometry, not the inter-particle interactions, and is essentially invariant as $N$ increases.

\subsection{Towards the Many-Body Limit}\label{subsec:scaling}
Although our analysis only goes up to $N=100$, we can approach the thermodynamic limit of a harmonically confined system by fixing $T$ and $\kappa\equiv Nk$ (setting $k=\kappa/N$ as $N$ varies), consistent with the thermodynamic limit scaling for two-dimensional harmonically confined fluids \cite{sandoval2008thermodynamics,holzmann2007superfluid}. This allows us to investigate whether the degeneracy persists as $N\to\infty$ in the liquid regime. The motivation and derivation of this scaling are given in Sec.~S1 of the Supplemental Material. We find that the second moment, $2\langle Q\rangle/N^2$, which measures the mean-square cloud size in units $\sigma^2$, changes by less than $2\%$ across the matched comparisons. The changes are smaller for the $N=50$ to $N=100$ comparisons, ranging from approximately $0.34\%$ to $0.49\%$ across the matched values of $Nk$ (see Fig.S1). This suggests that the scaling method used will keep the density profiles consistent for systems with varying $N$ values, allowing us to probe larger and larger systems with a constant density. 

At these matched points, the friction ratio $\zeta_{k\beta}/\sqrt{\zeta_{kk}\zeta_{\beta\beta}}$ remains close to one and increasingly approaches one as $N$ increases in most matched comparisons and in all of the $N=50$ to $N=100$ comparisons. 

The weak size dependence of both the cloud-size measure and the friction ratio when scaled to keep density constant makes persistence of near-degeneracy at larger $N$ plausible along this fixed-$Nk$ scaling. However, as previously stated, our simulations only extend to $N=100$, so this finite-size trend does not establish the asymptotic $N\to\infty$ behavior.

\section{Discussion and Conclusion}
\label{sec:discussion}
In summary, we have shown that for $N$ harmonically trapped LJ particles in the liquid phase, the thermodynamic geometry is trap-dominated and approximately $N$-independent. Optimal finite-time protocols are well approximated by the single-particle result for all $N$ values studied, providing a rigorous foundation for applying single-particle optimal control to many-body colloidal systems in this regime.

We have computed the friction tensor for $N = 10, 20, 50, 100$ interacting overdamped particles in a 2D harmonic trap across the liquid phase of $(k,\beta)$ parameter space. Our main finding is that the friction tensor remains nearly rank-1 for the full range of $N$ values we studied, as the ratio $\zeta_{k\beta}/\sqrt{\zeta_{kk}\zeta_{\beta\beta}} \approx 0.997$ is approximately $N$-independent, and the thermodynamically active direction in $(k,\beta)$ space varies by at most a few degrees between $N=10$ and $N=100$.

The physical origin of this result is clear: throughout the liquid phase,
the harmonic trap energy dominates the LJ interaction energy by a factor of
$4$--$15$ in fluctuation amplitude (see figure \ref{fig:fluctuation}(a)). The conjugate forces $X_k = -\beta Q$ and $X_\beta = -(kQ+V)$ are nearly perfectly correlated since $kQ \gg V$, maintaining the near-degeneracy of the metric that is exact for $N=1$. We estimate that an LJ interaction strength $\varepsilon^* \approx 4$--$15$ would break this degeneracy, but would also place the system outside the liquid phase. Decreasing the temperature would also lift the degeneracy, as seen in \ref{fig:fluctuation}(b), but would similarly cause the system to crystallize and again leave the liquid phase. This suggests that near-degeneracy of the thermodynamic metric is a \textit{generic} property of harmonically trapped LJ fluids rather than a special feature of the non-interacting limit.

Our results have positive practical implications: single-particle optimal protocols are a good approximation for many-body systems in this regime. An experimenter using an optical trap to manipulate a cluster of colloidal particles could use the single particle result as an appropriate guide to designing efficient protocols, rather than compute the full $N$-body friction tensor, with the caveat that the absolute dissipation scales with $N$.

\paragraph{Limitations.}
Our results are subject to some limitations, the first of which being that we restrict ourselves to the linear response regime where $\tau_\text{protocol} \gg \tau_\text{relax}$. Beyond this regime, the Sivak-Crooks framework is not guaranteed to remain valid, but this could be addressed with counterdiabatic corrections~\cite{ZhongDeWeese2024} extended to non-isothermal systems. This also limits our ability to explore the liquid–crystal transition, as the slow relaxation observed in the crystalline regime (\ref{subsec:bounds}) prevents us from reliably establishing the separation of timescales required by the slow-driving approximation. Secondly, our largest system size, $N = 100$, is still far from the true thermodynamic limit. Although our matched-scaling results make persistence at larger $N$ plausible (\ref{subsec:scaling}), larger-scale simulations are still needed to confirm that the $N$-independence persists beyond $N = 100$.

\paragraph{Future Directions.}
There are several natural extensions to this work. First, using $\varepsilon$ as a third control parameter alongside $k$ and $\beta$ would allow direct exploration of the degeneracy-breaking transition, at the cost of requiring a 3D thermodynamic manifold. Based on our estimates, the transition would occur near $\varepsilon \approx 4$--$15$ depending on other factors, but it would also likely be near or above the liquid-solid boundary. Hence, a softer interaction potential (e.g., Weeks-Chandler-Andersen or Yukawa) should be used to allow for stronger effective interactions without crystallization. Different theoretical frameworks, such as the beyond-linear-response framework of Zhong and DeWeese~\cite{ZhongDeWeese2024}, or the higher-order response framework of D'Ambrosia \textit{et al.}~\cite{DAmbrosia2025}, could extend our results to faster driving or help probe the crystalline regime where linear response breaks down \ref{subsec:bounds}. It would also be interesting to test whether the $N$-independence of the active direction is specific to the harmonic trap geometry, or whether it holds more generally for other confining potentials.

\begin{acknowledgments}
The authors would like to thank Adam Frim and Sam D'Ambrosia for many illuminating conversations and suggestions, as well as other insightful discussions that took place at the 2026 KITP program on "Non-equilibrium Dynamics, from Active Matter to Evolutionary Dynamics" at the University of California, Santa Barbara. This work was supported in part by the U.S. Army Research Laboratory and the U.S. Army Research Office under Contract No. W911NF-20-1-0151. 


\end{acknowledgments}

\bibliography{references}

@article{SivakCrooks2012,
  title = {Thermodynamic Metrics and Optimal Paths},
  author = {Sivak, David A. and Crooks, Gavin E.},
  journal = {Phys. Rev. Lett.},
  volume = {108},
  pages = {190602},
  year = {2012},
  publisher = {American Physical Society},
  doi = {10.1103/PhysRevLett.108.190602}
}

@article{Zulkowski2012,
  title = {Geometry of thermodynamic control},
  author = {Zulkowski, Patrick R. and Sivak, David A. and Crooks, Gavin E. and DeWeese, Michael R.},
  journal = {Phys. Rev. E},
  volume = {86},
  pages = {041148},
  year = {2012},
  publisher = {American Physical Society},
  doi = {10.1103/PhysRevE.86.041148}
}

@article{Schmiedl2007,
  title = {Optimal Finite-Time Processes in Stochastic Thermodynamics},
  author = {Schmiedl, Tim and Seifert, Udo},
  journal = {Phys. Rev. Lett.},
  volume = {98},
  pages = {108301},
  year = {2007},
  publisher = {American Physical Society},
  doi = {10.1103/PhysRevLett.98.108301}
}

@article{Seifert2012,
  title = {Stochastic thermodynamics, fluctuation theorems and molecular machines},
  author = {Seifert, Udo},
  journal = {Rep. Prog. Phys.},
  volume = {75},
  pages = {126001},
  year = {2012},
  doi = {10.1088/0034-4885/75/12/126001}
}

@article{ZhongDeWeese2024,
  title = {Beyond Linear Response: Equivalence between Thermodynamic Geometry
           and Optimal Transport},
  author = {Zhong, Adrianne and DeWeese, Michael R.},
  journal = {Phys. Rev. Lett.},
  year = {2024},
  volume = {133},
  issue = {5}
}

@article{Mastny2007,
  title = {Melting line of the {Lennard-Jones} system, infinite size, and full
           potential},
  author = {Mastny, Ethan A. and de Pablo, Juan J.},
  journal = {J. Chem. Phys.},
  volume = {127},
  pages = {104504},
  year = {2007},
  doi = {10.1063/1.2753149}
}

@article{Thompson2022,
  title = {{LAMMPS} - A flexible simulation tool for particle-based materials
           modeling at the atomic, meso, and continuum scales},
  author = {Thompson, Aidan P. and others},
  journal = {Comput. Phys. Commun.},
  volume = {271},
  pages = {108171},
  year = {2022},
  doi = {10.1016/j.cpc.2021.108171}
}

@article{arXiv2603,
  title = {Energy-Efficient Control of Interacting Microscopic Systems:
           When Longer Paths Save Energy},
  author = {Monter, S. and Stutzer, L. and Loos, S. and Bechinger, C.},
  journal = {arXiv:2603.16205},
  year = {2026},
  note = {Preprint}
}

@article{Plata2019,
  title = {Optimal work in a harmonic trap with bounded stiffness},
  author = {Plata, Carlos A. and Gu{\'e}ry-Odelin, David and Trizac, Emmanuel
            and Prados, Antonio},
  journal = {Phys. Rev. E},
  volume = {99},
  pages = {012140},
  year = {2019},
  doi = {10.1103/PhysRevE.99.012140}
}

@book{AllenTildesley2017,
  title     = {Computer Simulation of Liquids},
  author    = {Allen, Michael P. and Tildesley, Dominic J.},
  edition   = {2nd},
  publisher = {Oxford University Press},
  address   = {Oxford},
  year      = {2017},
  isbn      = {978-0-19-880319-5}
}

@article{Wadia2022,
  title   = {Solution to the {Fokker}-{Planck} equation for slowly 
             driven {Brownian} motion: Emergent geometry and a formula 
             for the corresponding thermodynamic metric},
  author  = {Wadia, Neha S. and Zarcone, Ryan V. and DeWeese, Michael R.},
  journal = {Phys. Rev. E},
  volume  = {105},
  pages   = {034130},
  year    = {2022},
  doi     = {10.1103/PhysRevE.105.034130}
}

@article{Loos2024,
  title   = {Universal Symmetry of Optimal Control at the Microscale},
  author  = {Loos, Sarah A. M. and Monter, Samuel and Ginot, Felix 
             and Bechinger, Clemens},
  journal = {Phys. Rev. X},
  volume  = {14},
  pages   = {021032},
  year    = {2024},
  doi     = {10.1103/PhysRevX.14.021032}
}

@article{Jarzynski1997,
  title   = {Nonequilibrium Equality for Free Energy Differences},
  author  = {Jarzynski, C.},
  journal = {Phys. Rev. Lett.},
  volume  = {78},
  pages   = {2690--2693},
  year    = {1997},
  doi     = {10.1103/PhysRevLett.78.2690}
}

@article{CrooksFluctuation1999,
  title   = {Entropy production fluctuation theorem and the nonequilibrium 
             work relation for free energy differences},
  author  = {Crooks, Gavin E.},
  journal = {Phys. Rev. E},
  volume  = {60},
  pages   = {2721--2726},
  year    = {1999},
  doi     = {10.1103/PhysRevE.60.2721}
}

@article{Liphardt2002,
  title   = {Equilibrium Information from Nonequilibrium Measurements in 
             an Experimental Test of {Jarzynski's} Equality},
  author  = {Liphardt, Jan and Dumont, Sophie and Smith, Steven B. 
             and Tinoco, Ignacio and Bustamante, Carlos},
  journal = {Science},
  volume  = {296},
  number  = {5574},
  pages   = {1832--1835},
  year    = {2002},
  doi     = {10.1126/science.1071152}
}

@article{Ruppeiner1979,
  title   = {Thermodynamics: A {Riemannian} geometric model},
  author  = {Ruppeiner, George},
  journal = {Phys. Rev. A},
  volume  = {20},
  pages   = {1608--1613},
  year    = {1979},
  doi     = {10.1103/PhysRevA.20.1608}
}

@article{Wang2025ActiveMatter,
  title   = {Thermodynamic geometric control of active matter},
  author  = {Wang, Yating and Lei, Enmai and Ma, Yu-Han and Tu, Z. C. 
             and Li, Geng},
  journal = {Phys. Rev. E},
  volume  = {112},
  pages   = {054124},
  year    = {2025},
  doi     = {10.1103/p2gz-47vt}
}

@article{DAmbrosia2025,
  title   = {Higher-order response theory in stochastic thermodynamics 
             and optimal control},
  author  = {D'Ambrosia, Samuel H. and Zhong, Adrianne and DeWeese, 
             Michael R.},
  journal = {arXiv:2512.24540},
  year    = {2025},
  note    = {Preprint},
  url     = {https://arxiv.org/abs/2512.24540}
}

@article{BlaberSivak2023,
  title   = {Optimal Control in Stochastic Thermodynamics},
  author  = {Blaber, Steven and Sivak, David A.},
  journal = {J. Phys. Commun.},
  volume  = {7},
  pages   = {033001},
  year    = {2023},
  doi     = {10.1088/2399-6528/acbf04}
}

@article{BrandnerSaito2020,
  title   = {Thermodynamic Geometry of Microscopic Heat Engines},
  author  = {Brandner, Kay and Saito, Keiji},
  journal = {Phys. Rev. Lett.},
  volume  = {124},
  pages   = {040602},
  year    = {2020},
  doi     = {10.1103/PhysRevLett.124.040602}
}

@article{RotskoffCrooks2015,
  title   = {Optimal control in nonequilibrium systems: Dynamic {Riemannian} geometry of the {Ising} model},
  author  = {Rotskoff, Grant M. and Crooks, Gavin E.},
  journal = {Phys. Rev. E},
  volume  = {92},
  pages   = {060102},
  year    = {2015},
  doi     = {10.1103/PhysRevE.92.060102}
}

@article{RotskoffCrooksVandenEijnden2017,
  title   = {Geometric approach to optimal nonequilibrium control: Minimizing dissipation in nanomagnetic spin systems},
  author  = {Rotskoff, Grant M. and Crooks, Gavin E. and Vanden-Eijnden, Eric},
  journal = {Phys. Rev. E},
  volume  = {95},
  pages   = {012148},
  year    = {2017},
  doi     = {10.1103/PhysRevE.95.012148}
}

@article{LouwerseSivak2022,
  title   = {Multidimensional minimum-work control of a {2D} {Ising} model},
  author  = {Louwerse, Megan D. and Sivak, David A.},
  journal = {J. Chem. Phys.},
  volume  = {156},
  pages   = {194108},
  year    = {2022},
  doi     = {10.1063/5.0095130}
}

@article{GuptaKlappSivak2023,
  title   = {Efficient control protocols for an active {Ornstein-Uhlenbeck} particle},
  author  = {Gupta, Deepak and Klapp, Sabine H. L. and Sivak, David A.},
  journal = {Phys. Rev. E},
  volume  = {108},
  pages   = {024117},
  year    = {2023},
  doi     = {10.1103/PhysRevE.108.024117}
}

@article{BlickleBechinger2012,
  title   = {Realization of a micrometre-sized stochastic heat engine},
  author  = {Blickle, Valentin and Bechinger, Clemens},
  journal = {Nat. Phys.},
  volume  = {8},
  pages   = {143--146},
  year    = {2012},
  doi     = {10.1038/nphys2163}
}

@article{Martinez2016BrownianCarnot,
  title   = {Brownian Carnot engine},
  author  = {Mart\'inez, Ignacio A. and Rold\'an, \'Edgar and Dinis, Luis and Petrov, Dmitri and Parrondo, Juan M. R. and Rica, Ra\'ul A.},
  journal = {Nat. Phys.},
  volume  = {12},
  pages   = {67--70},
  year    = {2016},
  doi     = {10.1038/nphys3518}
}

@article{Rossnagel2016SingleAtom,
  title   = {A single-atom heat engine},
  author  = {Ro{\ss}nagel, Johannes and Dawkins, Samuel T. and Tolazzi, Karl N. and Abah, Obinna and Lutz, Eric and Schmidt-Kaler, Ferdinand and Singer, Kilian},
  journal = {Science},
  volume  = {352},
  pages   = {325--329},
  year    = {2016},
  doi     = {10.1126/science.aad6320}
}

@article{GomezMarin2008,
  author  = {Gomez-Marin, Alex and Schmiedl, Tim and Seifert, Udo},
  title   = {Optimal protocols for minimal work processes in underdamped stochastic thermodynamics},
  journal = {The Journal of Chemical Physics},
  volume  = {129},
  number  = {2},
  pages   = {024114},
  year    = {2008},
  doi     = {10.1063/1.2948948}
}

@article{ThenEngel2008,
  author  = {Then, Holger and Engel, Andreas},
  title   = {Computing the optimal protocol for finite-time processes in stochastic thermodynamics},
  journal = {Physical Review E},
  volume  = {77},
  number  = {4},
  pages   = {041105},
  year    = {2008},
  doi     = {10.1103/PhysRevE.77.041105}
}

@article{Kubo1966,
  title   = {The fluctuation-dissipation theorem},
  author  = {Kubo, Ryogo},
  journal = {Rep. Prog. Phys.},
  volume  = {29},
  number  = {1},
  pages   = {255--284},
  year    = {1966},
  doi     = {10.1088/0034-4885/29/1/306}
}

@article{Marconi2008,
  author  = {Marconi, Umberto Marini Bettolo and Puglisi, Andrea and Rondoni, Lamberto and Vulpiani, Angelo},
  title   = {Fluctuation--dissipation: Response theory in statistical physics},
  journal = {Physics Reports},
  volume  = {461},
  number  = {4--6},
  pages   = {111--195},
  year    = {2008},
  doi     = {10.1016/j.physrep.2008.02.002},
  eprint  = {0803.0719},
  archivePrefix = {arXiv}
}

@article{Thorneywork2014,
  author  = {Thorneywork, Alice L. and Roth, Roland and Aarts, Dirk G. A. L. and Dullens, Roel P. A.},
  title   = {Communication: Radial distribution functions in a two-dimensional binary colloidal hard sphere system},
  journal = {The Journal of Chemical Physics},
  volume  = {140},
  number  = {16},
  pages   = {161106},
  year    = {2014},
  doi     = {10.1063/1.4872365}
}

@article{PerezPellitero2006,
  author  = {P{\'e}rez-Pellitero, Javier and Ungerer, Philippe and Orkoulas, Gerassimos and Mackie, Allan D.},
  title   = {Critical point estimation of the {Lennard-Jones} pure fluid and binary mixtures},
  journal = {The Journal of Chemical Physics},
  volume  = {125},
  number  = {5},
  pages   = {054515},
  year    = {2006},
  doi     = {10.1063/1.2227027}
}

@book{HansenMcDonald2006,
  author    = {Hansen, Jean-Pierre and McDonald, Ian R.},
  title     = {Theory of Simple Liquids},
  edition   = {3rd},
  publisher = {Academic Press},
  address   = {London},
  year      = {2006}
}

@article{Khrapak2011,
  author  = {Khrapak, Sergey A. and Morfill, Gregor E.},
  title   = {Accurate freezing and melting equations for the {Lennard-Jones} system},
  journal = {The Journal of Chemical Physics},
  volume  = {134},
  number  = {9},
  pages   = {094108},
  year    = {2011},
  doi     = {10.1063/1.3561698},
  eprint  = {1104.2754},
  archivePrefix = {arXiv}
}

@article{Weinhold1975,
  title   = {Metric geometry of equilibrium thermodynamics},
  author  = {Weinhold, Frank},
  journal = {J. Chem. Phys.},
  volume  = {63},
  pages   = {2479--2483},
  year    = {1975},
  doi     = {10.1063/1.431689}
}

@article{SalamonBerry1983,
  title   = {Thermodynamic length and dissipated availability},
  author  = {Salamon, Peter and Berry, R. Stephen},
  journal = {Phys. Rev. Lett.},
  volume  = {51},
  pages   = {1127--1130},
  year    = {1983},
  doi     = {10.1103/PhysRevLett.51.1127}
}

@article{SalamonNultonIhrig1984,
  title   = {On the relation between entropy and energy versions 
             of thermodynamic length},
  author  = {Salamon, Peter and Nulton, James and Ihrig, Edwin},
  journal = {J. Chem. Phys.},
  volume  = {80},
  pages   = {436},
  year    = {1984},
  doi     = {10.1063/1.446467}
}

@article{Schlogl1985,
  title   = {Thermodynamic metric and stochastic measures},
  author  = {Schl{\"o}gl, Friedrich},
  journal = {Z. Phys. B},
  volume  = {59},
  pages   = {449--454},
  year    = {1985},
  doi     = {10.1007/BF01328857}
}

@article{BrodyRivier1995,
  title   = {Geometrical aspects of statistical mechanics},
  author  = {Brody, Dorje and Rivier, Nicolas},
  journal = {Phys. Rev. E},
  volume  = {51},
  pages   = {1006--1011},
  year    = {1995},
  doi     = {10.1103/PhysRevE.51.1006}
}

@article{Crooks2007,
  title   = {Measuring thermodynamic length},
  author  = {Crooks, Gavin E.},
  journal = {Phys. Rev. Lett.},
  volume  = {99},
  pages   = {100602},
  year    = {2007},
  doi     = {10.1103/PhysRevLett.99.100602}
}

@article{FengCrooks2009,
  title   = {Far-from-equilibrium measurements of thermodynamic length},
  author  = {Feng, Erik H. and Crooks, Gavin E.},
  journal = {Phys. Rev. E},
  volume  = {79},
  pages   = {012104},
  year    = {2009},
  doi     = {10.1103/PhysRevE.79.012104}
}

@article{FriedbergCameron1970,
  author  = {Friedberg, R. and Cameron, J. E.},
  title   = {Test of the {M}onte {C}arlo Method: Fast Simulation of a Small {I}sing Lattice},
  journal = {The Journal of Chemical Physics},
  volume  = {52},
  number  = {12},
  pages   = {6049--6058},
  year    = {1970},
  doi     = {10.1063/1.1672907}
}

@article{sandoval2008thermodynamics,
  title = {Thermodynamics of trapped gases: Generalized
           mechanical variables, equation of state,
           and heat capacity},
  author = {Sandoval-Figueroa, Nadia and
            Romero-Roch{\'i}n, V{\'i}ctor},
  journal = {Physical Review E},
  volume = {78},
  pages = {061129},
  year = {2008},
  doi = {10.1103/PhysRevE.78.061129}
}

@article{holzmann2007superfluid,
  title = {Superfluid transition of homogeneous and
           trapped two-dimensional Bose gases},
  author = {Holzmann, Markus and Baym, Gordon and
            Blaizot, Jean-Paul and Lalo{\"e}, Franck},
  journal = {Proceedings of the National Academy of Sciences},
  volume = {104},
  number = {5},
  pages = {1476--1481},
  year = {2007},
  doi = {10.1073/pnas.0609957104}
}
\clearpage
\onecolumngrid



\renewcommand{\theequation}{S\arabic{equation}}
\renewcommand{\thefigure}{S\arabic{figure}}
\renewcommand{\thetable}{S\arabic{table}}

\renewcommand{\thesection}{S\arabic{section}}
\renewcommand{\thesubsection}{\thesection.\arabic{subsection}}





\begin{center}
    {\large\bfseries Supplemental Material\par}
    \vspace{1em}

    Hana Mir$^{1,2}$ and Michael R. DeWeese$^{1,2,3}$
    
    \vspace{0.5em}

    {\small\itshape
    $^1$Department of Physics, University of California,
    Berkeley, CA 94720, USA\\
    $^2$Redwood Center for Theoretical Neuroscience,
    University of California, Berkeley, CA 94720, USA\\
    $^3$Department of Neuroscience, University of California,
    Berkeley, CA 94720, USA
    \par}
\end{center}


\setcounter{section}{0}
\setcounter{equation}{0}
\setcounter{figure}{0}
\setcounter{table}{0}

\renewcommand{\thesection}{S\arabic{section}}
\renewcommand{\thesubsection}{\thesection.\arabic{subsection}}
\renewcommand{\theequation}{S\arabic{equation}}
\renewcommand{\thefigure}{S\arabic{figure}}
\renewcommand{\thetable}{S\arabic{table}}

\section{Thermodynamic scaling for the trapped Lennard--Jones fluid}
\label{app:scaling}

Increasing $N$ at fixed trap stiffness changes the density
profile of the trapped fluid. To account for this effect,
we consider a thermodynamic scaling in which the trap
stiffness decreases as $k=\kappa/N$, with $\kappa$, $T$,
and the LJ interaction parameters held fixed.

Within the local-density approximation, mechanical
equilibrium requires
\begin{equation}
    \frac{dP_{\mathrm{LJ}}(\rho(r),T)}{dr}
    =-kr\,\rho(r),
\end{equation}
where $P_{\mathrm{LJ}}(\rho,T)$ is the equation of state
of the interacting LJ fluid. Integrating from the trap
center to the dilute edge, where the pressure vanishes,
and using
\begin{equation}
    N=2\pi\int_0^\infty \rho(r)\,r\,dr,
\end{equation}
gives
\begin{equation}
    P_{\mathrm{LJ}}(\rho(0),T)
    =k\int_0^\infty \rho(r)\,r\,dr
    =\frac{Nk}{2\pi}
    =\frac{\kappa}{2\pi}.
\end{equation}
Thus, at fixed $\kappa$ and $T$, the central pressure
is fixed, and the central density is determined by the
LJ equation of state on the chosen liquid branch.

\begin{figure}[b]
    \centering
    \includegraphics[width=\textwidth]{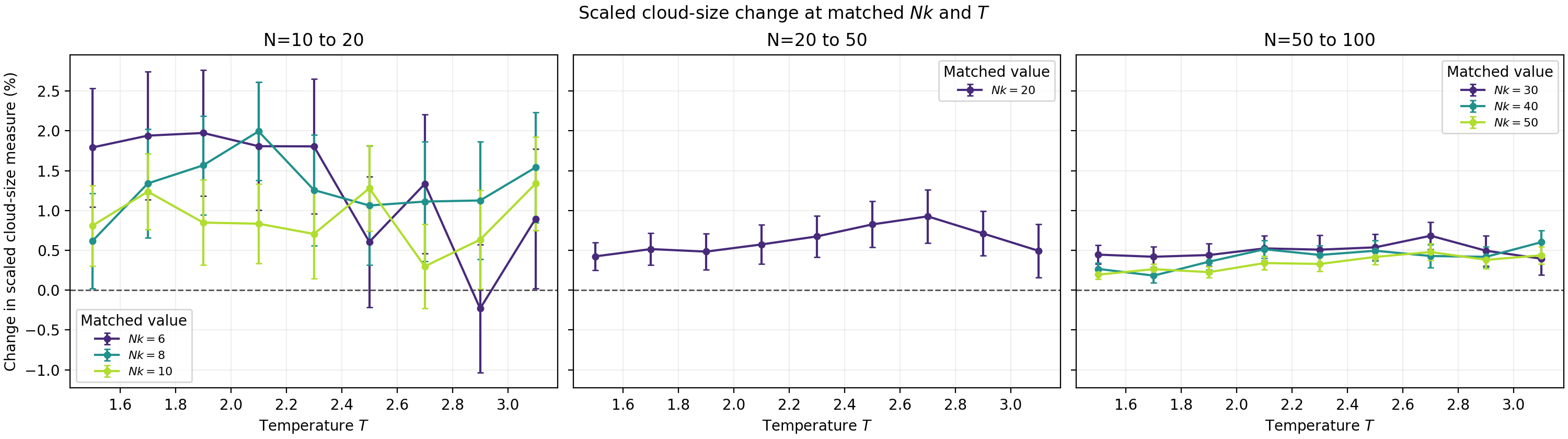}
    \caption{Percent change in the scaled second moment
    $2\langle Q\rangle/N^2$ between systems at fixed
    $\kappa=Nk$ and $T$. From left to right, the panels
    compare $N=10$ and $20$, $N=20$ and $50$, and
    $N=50$ and $100$. Each curve corresponds to a
    different value of $\kappa$ available within the
    simulated parameter grid.}
    \label{fig:cloud-size}
\end{figure}

Introducing the scaled radial coordinate $s=r/\sqrt{N}$
and substituting $k=\kappa/N$ into the force-balance
equation gives
\begin{equation}
    \frac{dP_{\mathrm{LJ}}(\rho(s),T)}{ds}
    =-\kappa s\,\rho(s).
\end{equation}
This equation has no explicit dependence on $N$.
Within the local-density approximation, the density
profile is therefore expected to approach a
size-independent form in the scaled coordinate $s$.
Consequently, the scaled second moment
\begin{equation}
    \frac{2\langle Q\rangle}{N^2}
    =\frac{2\pi}{N^2}\int_0^\infty \rho(r)r^3\,dr
    =2\pi\int_0^\infty \rho(s)s^3\,ds
\end{equation}
is also expected to become independent of $N$.
We test this prediction using simulations at matched
$(\kappa,T)$ values, as discussed in
Sec.~\ref{subsec:scaling}.

As shown in Fig.~\ref{fig:cloud-size}, the scaled second
moment varies by less than $2\%$ across all matched
comparisons and by less than $0.5\%$ between $N=50$
and $N=100$. These results are consistent with the
predicted density scaling, with larger finite-size
corrections observed for smaller systems.

The trapped thermodynamic limit can therefore be
approached by increasing $N$ at fixed $\kappa$ and $T$.
Although our simulations extend only to $N=100$, the
friction ratio remains close to unity along this scaling
and approaches unity in most matched comparisons
(Sec.~\ref{subsec:scaling}), suggesting that
near-degeneracy may persist at larger system sizes
within the liquid regime.

\section{Sensitivity of the friction tensor to correlation estimation}
\label{app:correlationchecks}

For $A,B\in\{Q,V\}$, we define the running integrals
$I_{AB}(t_c)=\int_0^{t_c}C_{AB}(t)\,dt$. The normalized
friction ratio is then
\begin{equation}
 R=\frac{kI_{QQ}+I_{QV}}
 {\sqrt{I_{QQ}(k^2I_{QQ}+2kI_{QV}+I_{VV})}}.
\end{equation}
Since common multiplicative errors cancel exactly in $R$,
we assess the sensitivity of the individual integrals and
the normalized ratio separately. All times below are in
units of $\tau_{\rm LJ}$.

\subsection{Equilibrium mean estimation}
\label{app:meanestimation}

Subtracting the time average of each finite trajectory
individually constrains its fluctuations to sum to zero,
introducing a bias that can produce artificial negative
correlation tails. We therefore estimate the equilibrium
means jointly across the $P=50$ independent replicas at
each state point.

Let $a_r$ and $b_r$ denote the time averages of $A$ and
$B$ in replica $r$, and $\bar a$ and $\bar b$ their
averages over replicas. We compute
\begin{align}
 D_r(m)&=\frac{1}{M_r-m}
 \sum_{s=0}^{M_r-m-1}
 (A_{r,s+m}-\bar a)(B_{r,s}-\bar b),\\
 \widehat C_{AB}(m)&=\frac{1}{P}\sum_{r=1}^P D_r(m)
 +\frac{S_{ab}}{P},
 \label{eq:pooledcov}
\end{align}
where $M_r$ is the number of samples in replica $r$ and
$S_{ab}$ is the sample covariance of the replica means.
The final term corrects for the leading bias associated
with estimating the equilibrium means from the same
replicas used to compute the correlations.

\subsection{Sensitivity to integration cutoff}
\label{app:lagcheck}

Using shared equilibrium means reduced the number of
liquid-state points exhibiting a decrease in $I_{QQ}$
between $t_c=8$ and $10$ from 240 to 137 out of 256.
The median signed relative change in $I_{QQ}$ was
$-0.34\%$, indicating little systematic drift across
the grid.

Over the same interval, the median absolute relative
changes in $I_{QQ}$, $I_{QV}$, and $I_{VV}$ were
3.06\%, 3.43\%, and 3.13\%, respectively. The normalized
friction ratio exhibited substantially weaker sensitivity,
with a median absolute range of $2.28\times10^{-4}$
over this interval. Increasing the integration cutoff
from $t_c=2$ to $10$ changed the grid-averaged ratio
from 0.996940 to 0.996644.

\subsection{Sensitivity to trajectory duration}
\label{app:durationcheck}

We repeated the analysis using the first 30, 45, and 60
time units of each production trajectory at 11
representative liquid-state points, including the four
corners of the $(k,T)$ grid at $N=10$ and $100$.

At fixed $t_c=10$, increasing the trajectory duration
from 45 to 60 resulted in median absolute relative
changes of 4.92\%, 5.43\%, and 2.93\% in $I_{QQ}$,
$I_{QV}$, and $I_{VV}$, respectively. The corresponding
median absolute change in $R$ was $1.68\times10^{-4}$.
Across all tested trajectory durations and integration
cutoffs $t_c\in\{4,6,8,10\}$, the mean ratio over
these 11 points ranged from 0.99568 to 0.99609.

\subsection{Sampling uncertainty and numerical integration}
\label{app:uncertainty}

We estimated sampling uncertainty at the same 11 state
points using 2,000 bootstrap resamples of the 50
independent replicas, keeping $Q$ and $V$ paired and
recomputing the full estimator for each resample.

At the full trajectory duration and $t_c=10$, the
pointwise 95\% bootstrap confidence intervals for $R$
lay below unity at 10 of the 11 points. At the remaining
point, $(N,k,T)=(100,0.3,2.3)$, we obtained
$R=0.999868$ with a confidence interval of
$[0.999200,1.000604]$. These intervals quantify sampling
uncertainty at the chosen integration cutoff.

Across all 256 interacting liquid-state points,
replacing trapezoidal integration with Simpson
integration changed $R$ by at most $3.46\times10^{-6}$,
while doubling the lag spacing changed $R$ by at most
$1.04\times10^{-5}$.

Together, these results support the robustness of
near-degeneracy over the tested windows, although the
individual integrals retain several-percent sensitivity
and the departure from perfect degeneracy remains
unresolved at some state points.

\subsection{Relaxation times in the liquid and crystalline regimes}
\label{app:relaxation}

To assess the validity of a single effective relaxation
timescale, we compare the exponential fits discussed in
the main text with the integrated autocorrelation time
\begin{equation}
 \tau_{\rm int}=\int_0^{10}
 \frac{C_{QQ}(t)}{C_{QQ}(0)}\,dt.
\end{equation}
For a single exponential integrated over a sufficiently
long time, these two estimates coincide. Across the 256
interacting liquid-state points, the median ratio
$\tau_{\rm int}/\tau_{\rm relax}$ was 1.006, with a
median absolute relative discrepancy of 7.6\%.

In the crystalline regime, the biexponential fit reduced
the residuals at all 18 state points, with the fitted
slow relaxation time exceeding the fitting window at
13 points. The median signed relative change in
$I_{QQ}$ between $t_c=8$ and $10$ was $+16.75\%$,
compared with $-0.34\%$ in the liquid regime. This
persistent growth illustrates the difficulty of
resolving crystalline relaxation within the available
correlation window.


\end{document}